\documentclass[10pt,openany,a4paper]{article}

\usepackage[paperheight=297mm,paperwidth=210mm,top=20mm,bottom=20mm,right=20mm,left=20mm,heightrounded]{geometry}

\usepackage{cmap}
\usepackage[T2A]{fontenc}
\usepackage[utf8]{inputenc}
\usepackage[english]{babel}

\usepackage{xr}
\usepackage{epigraph}
\usepackage{indentfirst} 

\usepackage{graphicx}
\usepackage[font=small,labelfont=bf]{caption}

\usepackage{latexsym}
\usepackage{amsfonts}
\usepackage{amsmath}
\usepackage{amssymb}

\usepackage{wasysym}

\newcommand{\p}{\partial}

\usepackage[pdftex,unicode=true,bookmarks=true]{hyperref} 

\newcommand{\affil}[1]{\\ #1}

\title{$p$-Adic Mathematics and Heat Transfer Processes in Cometary Nuclei}
\author{V. A. Dudchenko, M. G. Ivanov\affil{Moscow Institute of Physics and Technology}}
\date{December 25, 2026}

\begin{document}

\maketitle

\begin{abstract}
	Numerical models of heat conduction are studied for strongly inhomogeneous hierarchically organized (fractal) media in slowly proceeding nonstationary thermal processes.
The article considers possible models of heat transfer in cometary nuclei. Based on the available observational data, a hierarchical structure of cometary nuclei is assumed, and a model of heat transfer based on ultrametric heat conduction is constructed.
\end{abstract}

\tableofcontents

\section{Introduction}

\begin{figure}[htbp]
	\centering
	\includegraphics[width=0.7\textwidth]{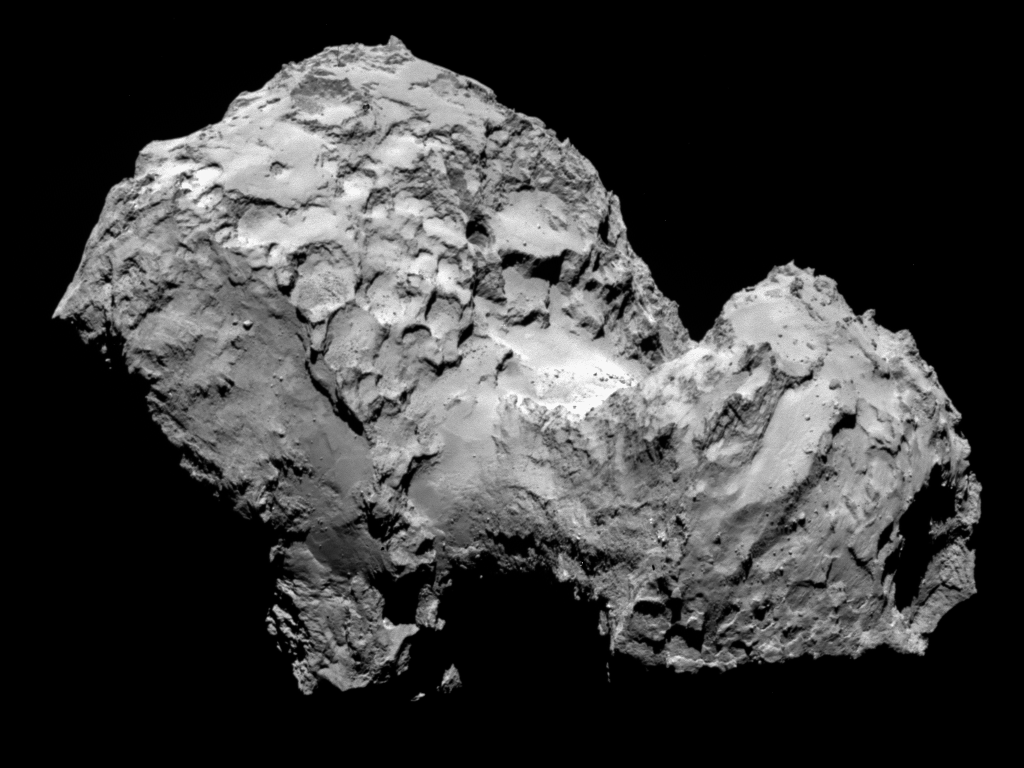}
	\caption{Comet 67P/Churyumov--Gerasimenko imaged by Rosetta's OSIRIS narrow-angle camera on 3 August 2014 from a distance of 285~km. The image resolution is 5.3~m/pixel. 
		Image credit: ESA/Rosetta/MPS for OSIRIS Team MPS/UPD/LAM/IAA/SSO/INTA/UPM/DASP/IDA. 
		Source: \url{https://www.esa.int/Science_Exploration/Space_Science/Rosetta/Comet_on_3_August_2014}}
	\label{fig:comet-67p-august-2014}
\end{figure}

Mathematical modeling of the heat and mass transfer processes in cometary nuclei is relevant for astrophysical problems, but it is complicated by the lack of information about the structure of cometary nuclei at intermediate scales: we have photographs (and three-dimensional models based on them) showing the shape of cometary nuclei \cite{Sierks2015,Preusker2017,Massironi2015} (see fig. \ref{fig:comet-67p-august-2014}), and microscopic studies of individual dust particles of cometary matter and information about its composition \cite{Bentley2016,Langevin2016,Mannel2016}, whereas little is known so far about the structure of the bulk of cometary nuclei.
For the structure of the cometary nucleus we also have such global characteristics as the mean density and the porosity.

To estimate the dependence of the porosity on the depth (through the dielectric permittivity), there are radar measurements (for 67P/Churyumov--Gerasimenko) showing the presence of a relatively dense crust (40--55\% porosity), and a further growth of the porosity (a decrease of the dielectric permittivity) with depth \cite{Lethuillier2016,Brouet2016,Kamoun2014,Kofman2015,Groussin2019}.
The mean porosity for 67P is estimated at 70--75\% \cite{Jorda2016,Paetzold2019,Groussin2019}.
In what follows we will focus on 67P as a typical and the most thoroughly studied cometary nucleus.

Interestingly, the estimates of the porosity coincide with the percolation thresholds in three-dimensional space.
The percolation threshold depends on the lattice and on whether the fraction of the removed bonds or the fraction of the removed sites is considered \cite{Stauffer2003}.
The site percolation thresholds (numerically estimated for not too ``loose'' lattices), from 0.19 occupied sites for the face-centered cubic lattice to 0.31 for the simple cubic lattice, give a porosity approximately corresponding to the maximum possible porosity of 67P $\phi=0.8$ \cite{TorquatoJiao2013,Wang2013}.
The bond percolation thresholds, from 0.12 for the face-centered cubic lattice to 0.25 for the simple cubic one, also give close values of the porosity \cite{LorenzZiff1998}.

Of course, percolation on a regular crystal lattice cannot exactly model the process of the formation of a cometary nucleus; percolation on a random lattice or continuum percolation of overlapping particles (the Boolean model) \cite{Garboczi1995} would be more adequate, but with the present accuracy of the observational data such differences are not significant.

The percolation threshold corresponds to the formation of a connected cluster with a diameter\footnote{By diameter we mean the maximum distance between two points belonging to one connected cluster.} of the order of the size of the system. If the structure of the cometary nucleus is at this threshold, this means that its elements are held with respect to each other by the minimal number of bonds that preserves connectivity (a decrease in the number of bonds leads to a loss of connectivity), and it may turn out that not the whole cometary nucleus enters one connected cluster. If the porosity of the nucleus increases with depth, one could expect a ``rattle effect'': inside the nucleus there may exist fragments not connected with the main mass of the nucleus, which at large distances from the Sun can freeze onto the crust and, upon activation of the cometary nucleus when it approaches the Sun, detach\footnote{The rattle effect is a hypothesis assuming an almost homogeneous structure of the cometary nucleus. We formulate it, but consider it unlikely, since we consider the hierarchical structure more probable.}.

The above considerations concerning the percolation threshold and the rattle effect assume that at the intermediate scales, between the scale of a dust particle and the scale of the cometary nucleus, there are practically no structures, except, perhaps, a relatively dense crust.
Meanwhile, the porosity obtained at the percolation threshold is easy to exceed if one assumes a hierarchical structure of the nucleus: first dust particles stick together into agglomerates of level 1 with voids of level 1 between them, then agglomerates of level 1 stick together into agglomerates of level 2 with voids of level 2 between them, and so on, up to the size of the cometary nucleus as a whole. That is, the structure of the cometary nucleus may turn out to be self-similar (fractal). At the same time, at each level the percolation threshold may be exceeded; for example, the rigidity threshold may be reached, when the bonds of the structural elements do not allow them to rotate with respect to each other \cite{Jacobs1995}, and the mean porosity of the nucleus as a whole can reach the porosity at one level raised to the power equal to the number of the levels of the hierarchy.

The hypothesis of the hierarchical structure of the cometary nucleus may be considered confirmed by the observations at the minimal and the maximal scales: individual dust particles have a fractal structure \cite{Bentley2016,Mannel2016,Fulle2017,Guttler2019}, and the cometary nucleus as a whole often looks like the result of the loose agglomeration of several agglomerates of similar size, between which voids are sometimes noticeable \cite{Massironi2015,Rickman2015,Davidsson2016,Nesvorny2018}.
The paper \cite{Davidsson2016} states directly: ``We argue that comets formed by \textit{hierarchical} agglomeration out of material that remained after TNO formation\dots''.


For a hierarchically organized cometary nucleus, the use of the heat conduction and diffusion equations for a homogeneous medium appears to be an unjustified simplification; therefore we tried to select generalized heat conduction operators that take into account the hierarchical structure of the nucleus.
The presented operators are relaxation ones, which follows from the fact that all the eigenvalues $\lambda_i$, except for a single zero eigenvalue $\lambda_0$ corresponding to the constant uniform temperature distribution, are negative.
The lack of experimental data does not allow us to count on constructing a detailed numerical model of the heat and mass transfer processes in a cometary nucleus; therefore our models should be regarded as qualitative. We will not make them excessively complicated (such a complication would would exceed the limits of accuracy) and we give preference to the simplest models reproducing the effects of the hierarchical structure.

\section{Geometry of the agglomerates\label{sec:geom}}

We will consider heat conduction in a hierarchically organized medium at the intermediate scales --- large as compared with the size of the minimal structural element (a dust particle), but small as compared with the size of the cometary nucleus. Under these conditions we can treat the problem as one-dimensional (a single coordinate along the normal to the surface of the nucleus). The numerical solution of the generalized heat conduction problem will be carried out on a one-dimensional lattice. Due to the hierarchical structure of the agglomerates, the geometry of this lattice in our model deserves a special description.

We will assume that, when passing to the next level of the hierarchy, the linear size of a structural element changes by a factor of two, $p=2$. This is sufficiently illustrative and, in addition, roughly corresponds to the structure of cometary nuclei at the top level of the hierarchy (the ``duckling'' 67P, like a number of other cometary nuclei, consists of two elements of similar size). One may expect that in three-dimensional space each structural element consists of 4--8 structural elements of half the size. However, we can change the parameter $p$ or make it dependent on the level of the hierarchy (it can even be made random).

We took the lattice size $N=2^n$; integer binary numbers were used to number the lattice sites
\[
  X=\sum_{k=0}^{n-1} x_k\,2^k,\qquad x_k\in\{0,1\}.
\]
The digit $x_k$ shows to which of the two adjacent agglomerates of level $k$ the point belongs.

The real distance between the points is defined through the absolute value of the difference of the coordinates
\[
  d_\mathbb{R}(X,Y)=|X-Y|.
\]

To describe the hierarchical structure it is useful to introduce the 2-adic coordinates and the 2-adic distances between the points.
The 2-adic coordinate $\xi$ is obtained from the real one by reversing the digits of the binary representation of $X$:
\[
  \xi(X)=\sum_{k=0}^{n-1} x_{n-k-1}\,2^k,\qquad x_k\in\{0,1\}.
\]
One can define the 2-adic valuation $\gamma$ (the exponent of the factor highest power of 2 dividing the number) $\xi=2^{\gamma}\cdot r$, where $r$ is an odd integer.
The 2-adic distance is defined through the 2-adic norm
\[
  d_2(X,Y)=\|\xi(X)-\xi(Y)\|_2,
\]
where
\[
  \|\xi\|_2=\left\{\begin{array}{cc}
  	0,&\xi=0,\\
  	2^{-\gamma},&\xi\not=0.
  \end{array}\right.\qquad
  \text{~is an odd integer}.
\]
The 2-adic distance satisfies the strong triangle inequality
\[
  d_2(X,Y)\leqslant\max(d_2(X,Z),d_2(Y,Z)),
\]
that is, it is \textit{ultrametric}; in particular, it follows that in such a metric any triangle is isosceles, and two balls either do not intersect or one of them is a subset of the other. Such 2-adic balls correspond exactly to the hierarchically organized agglomerates: two such agglomerates either do not intersect or one of them lies inside the other.

A 2-adic distance of $2^{-\gamma}$ between two points means that the minimal agglomerate containing both points constitutes a fraction $2^{-\gamma}$ of the lattice; such an agglomerate has the rank $\gamma$, if the whole segment is assumed to have rank 0, its halves --- rank 1, and so on.

2-adic numbers (and, more generally, $p$-adic numbers) originally arose in the problems of number theory and were later applied to the problems of mathematical physics. For these purposes, $p$-adic analysis was developed by the scientific school of V.S.~Vladimirov; at present it is a well-developed mathematical theory \cite{VVZ}.

\section{Heat conduction in a hierarchically organized medium}

The lattice introduced above (see \S \ref{sec:geom}) has two different distances: the real one and the 2-adic one. In constructing the heat conduction operator, both of these distances should be taken into account.

\begin{figure}[htbp] \centering 
\begin{minipage}{0.48\textwidth} 
	\centering \includegraphics[width=\textwidth]{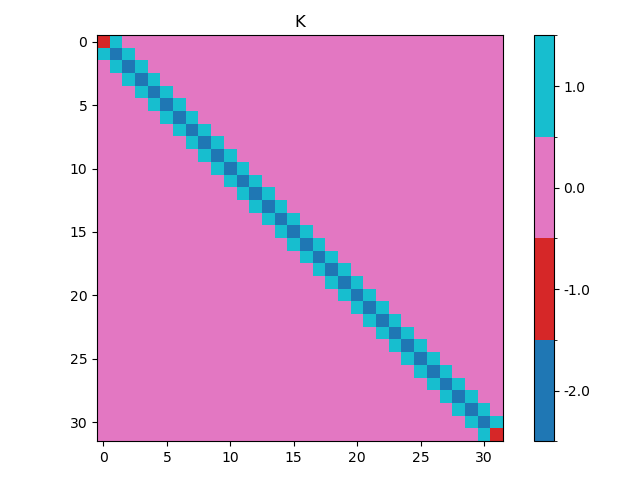} 
	\caption{Structure of the matrix of the Laplace operator (operator $\Delta$, Neumann boundary conditions)} \label{fig:lapl-32} 
\end{minipage} \hfill  
\begin{minipage}{0.48\textwidth} 
\centering \includegraphics[width=\textwidth]{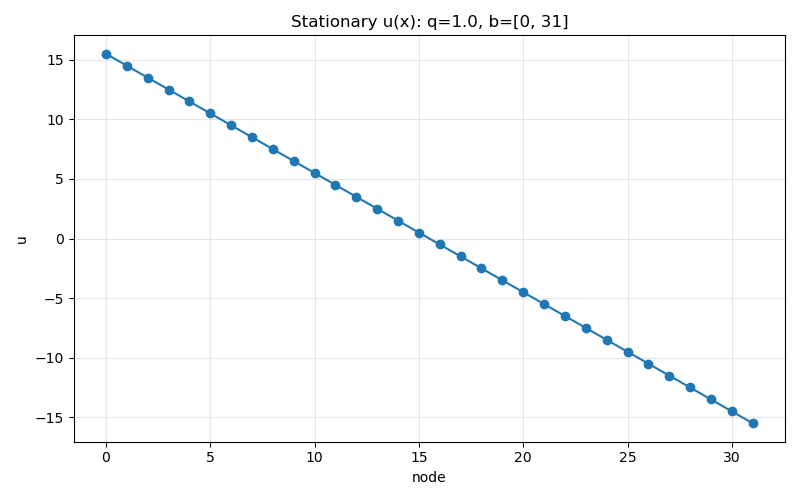} 
\caption{Temperature profile for a homogeneous medium (the Laplace operator $\Delta$)} \label{fig:lapl} 
\end{minipage}
\end{figure}

To compare different heat conduction operators, which become matrices upon the transition to a discrete lattice, we will use the solutions of the steady‑state heat conduction problem with a source at the left end of the segment and a sink (of the same absolute value) at the right end of the segment (the \textit{temperature profile}). For the usual heat conduction operator (the matrix structure is shown in Fig.~\ref{fig:lapl-32}) the temperature under such conditions changes linearly with the coordinate, and the corresponding plot is the straight line at Fig.~\ref{fig:lapl}.

\begin{figure}[htbp] \centering 
	\begin{minipage}{0.48\textwidth} 
	\centering \includegraphics[width=\textwidth]{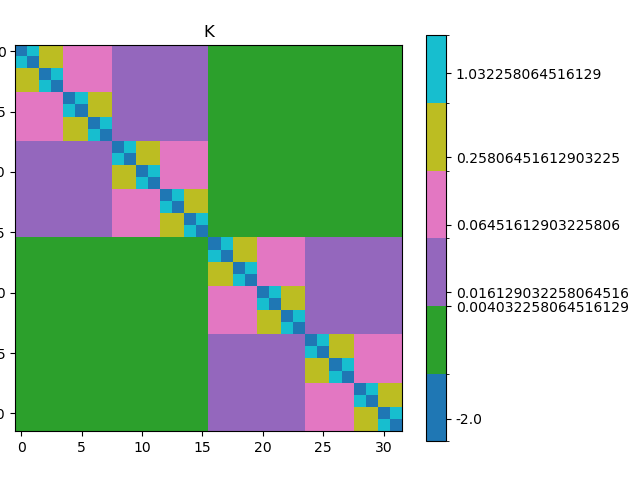} 
	\caption{Structure of the matrix of the Vladimirov operator $V^2$} \label{fig:vladimirov-32} 
	\end{minipage} \hfill 
	\begin{minipage}{0.48\textwidth} 
	\centering \includegraphics[width=\textwidth]{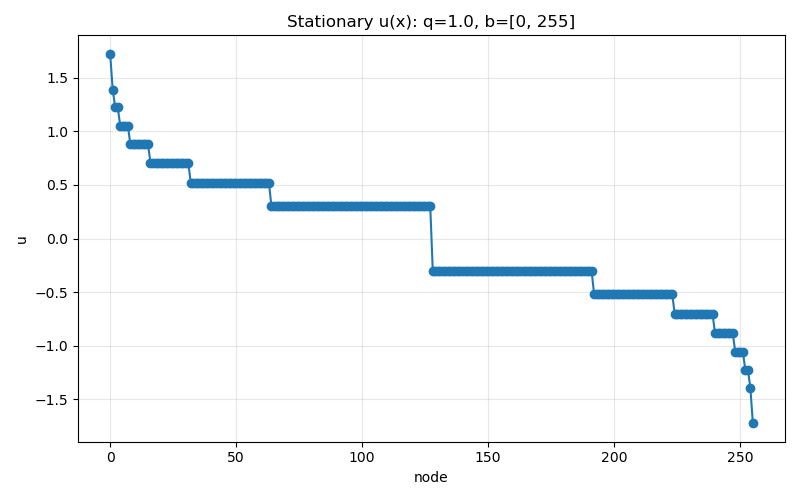} 
	\caption{Temperature profile for a hierarchical medium with nonlocality (the Vladimirov operator $V^2$)} \label{fig:vladimirov-profil} 
	\end{minipage}
\end{figure}

The Laplace operator $\Delta=\frac{\p^2~}{\p x^2}$ takes into account only the real distance between the points and completely ignores the 2-adic distance (and the hierarchical structure of the agglomerates associated with it). The other extreme case is the Vladimirov operator, which takes into account only the 2-adic distance between the points.
\[
  V^\alpha f(X)=\int \frac{f(Y)-f(X)}{d_2^\alpha(X,Y)}\,dY.
\]
The integration measure here is understood in the 2-adic sense: the measure of a agglomerate of rank $\gamma$ is equal to $2^{-\gamma}$. On the lattice, summation is used instead of integration, and the Vladimirov operator is represented by the Parisi matrix\footnote{Due to the symmetries under permutation of the agglomerates of one level that constitute a single agglomerate of the next level, such matrices are easily diagonalized analytically by passing to the basis of the Walsh functions (for $p=2$) or the Vilenkin functions (for $p>2$).}. The structure of such a matrix for the case $N=32$, $\alpha=2$ is shown in Fig.~\ref{fig:vladimirov-32}, and the corresponding temperature profile in Fig.~\ref{fig:vladimirov-profil}.
In such a matrix, each next (smaller in size) off-diagonal block is filled with identical positive numbers, which are smaller than those in the preceding block by a factor of $p^\alpha=2^\alpha$, and the diagonal elements are determined from the condition of conservation of the thermal energy (vanishing of the sum of the matrix elements in each row). The choice $\alpha=2$ seems preferable, since in this case, upon the transition to the continuous limit, the matrices of the Vladimirov and Laplace operators scale in the same way.

The steps in the thermal profile for the Vladimirov operator (Fig.~\ref{fig:vladimirov-profil}) arise due to the equalization of the temperatures within the agglomerates, within which the 2-adic distances to the source and the sink are fixed. That is, within each agglomerate that contains no sources and sinks, the solution of the steady‑state heat conduction problem is constant.

From the structure of the matrix of the Vladimirov operator (Fig.~\ref{fig:vladimirov-32}) we see that this operator is nonlocal: the matrix contains nonzero (though small) elements corresponding to the lattice sites separated by arbitrarily large distances. Nonlocality within one or two lower levels of the hierarchy (at the level of sand grains and pebbles) could be introduced to take into account the radiative heat conduction, but nonlocality at larger scales is hardly physically meaningful.

\begin{figure}[htbp] \centering 
	\begin{minipage}{0.48\textwidth} 
		\centering \includegraphics[width=\textwidth]{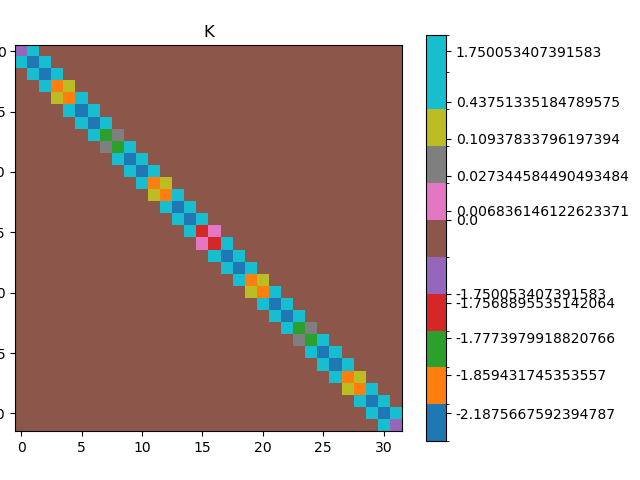} 
		\caption{Structure of the heat conduction matrix for a hierarchically organized medium (without nonlocality, operator $V^2_1$, 32x32 matrix)} \label{fig:ierarch-lapl32str} 
	\end{minipage} \hfill 
	\begin{minipage}{0.48\textwidth} 
		\centering \includegraphics[width=\textwidth]{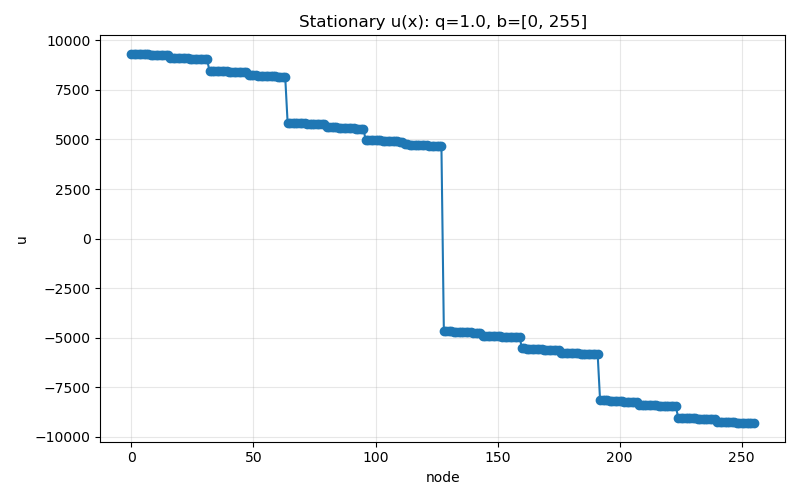} 
		\caption{Temperature profile for a hierarchically organized medium (without nonlocality, operator $V^2_1$)} \label{fig:ierarch-lapl} 
	\end{minipage} 
\end{figure}

We can combine the hierarchical character of the heat conduction operator with locality if, in the matrix of the Vladimirov operator $V^\alpha_w$, we set to zero all the elements standing farther from the diagonal than some nonlocality parameter $w$ (and correct the diagonal elements so that the sum over each row remains zero). At $w=1$ the Vladimirov operator $V^2_1$ turns into a hierarchically organized Laplace operator: the heat conduction between the agglomerates of rank $\gamma$ is proportional to $2^{\alpha\gamma}$ (see Fig.~\ref{fig:ierarch-lapl32str}). The corresponding temperature profile (Fig.~\ref{fig:ierarch-lapl}) differs qualitatively from the temperature profile for the Vladimirov operator (Fig.~\ref{fig:vladimirov-profil}).

\begin{figure}[htbp] \centering 
	\begin{minipage}{0.48\textwidth} 
		\centering \includegraphics[width=\textwidth]{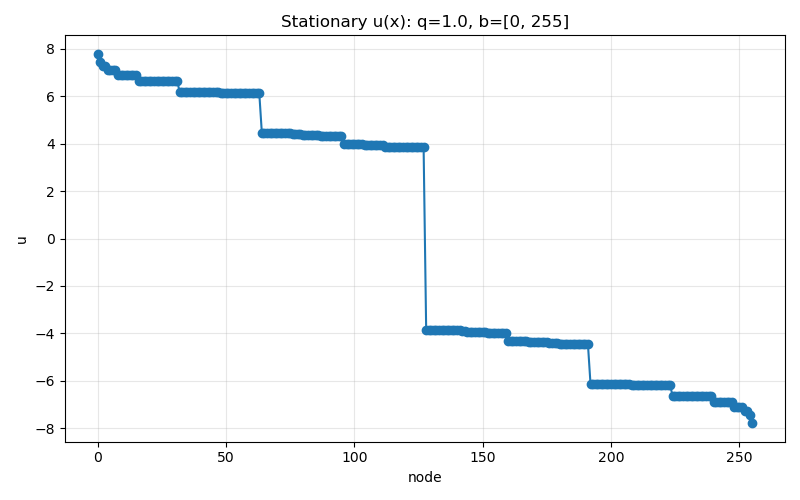} 
		\caption{Temperature profile for a hierarchical medium with bounded (up to 1/4 of the lattice) nonlocality (the Vladimirov operator $V^2_{63}$)} \label{fig:vladimirov_lenta-w63} 
	\end{minipage} \hfill 
	\begin{minipage}{0.48\textwidth} 
		\centering \includegraphics[width=\textwidth]{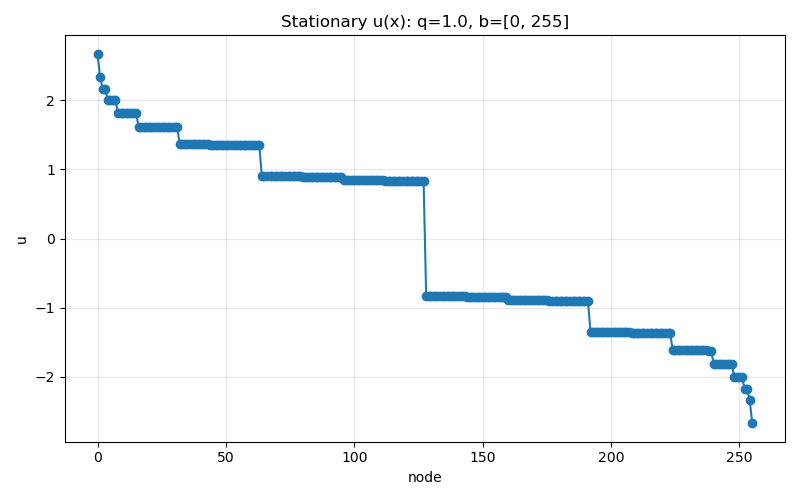} 
		\caption{Temperature profile for a hierarchical medium with bounded (up to 1/2 of the lattice) nonlocality (the Vladimirov operator $V^2_{127}$)} \label{fig:vladimirov_lenta-w127} 
	\end{minipage} 
\end{figure}

Figures \ref{fig:vladimirov_lenta-w63} and \ref{fig:vladimirov_lenta-w127} show the variation of the temperature profile with increasing nonlocality parameter $w$.

\begin{figure}[htbp] \centering 
	\begin{minipage}{0.48\textwidth} 
		\centering \includegraphics[width=\textwidth]{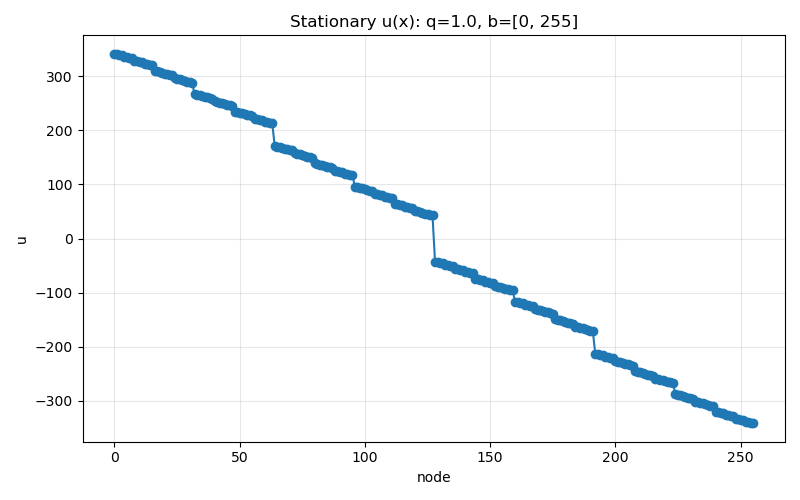} 
		\caption{Temperature profile for a hierarchically organized medium (without nonlocality, $V^1_1$)} \label{fig:lapl-a1} 
	\end{minipage} \hfill 
	\begin{minipage}{0.48\textwidth} 
		\centering \includegraphics[width=\textwidth]{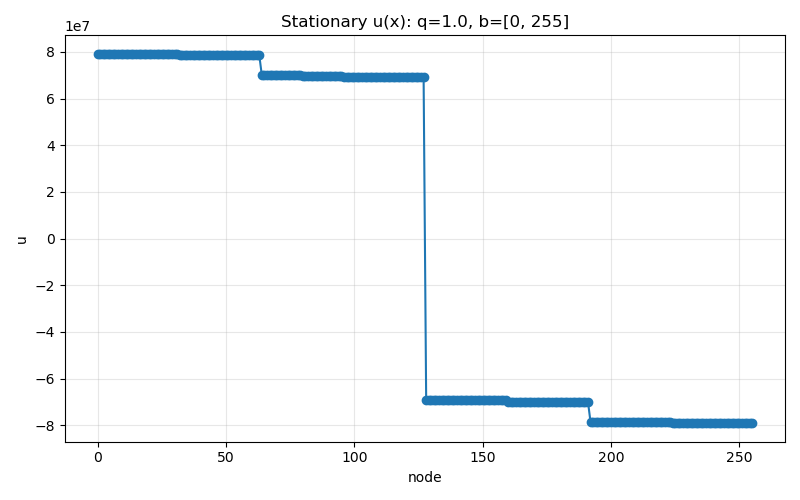} 
		\caption{Temperature profile for a hierarchically organized medium (without nonlocality, $V^4_1$)} \label{fig:lapl-a4} 
	\end{minipage} 
\end{figure}

\begin{figure}[htbp] \centering 
	\begin{minipage}{0.48\textwidth} 
		\centering \includegraphics[width=\textwidth]{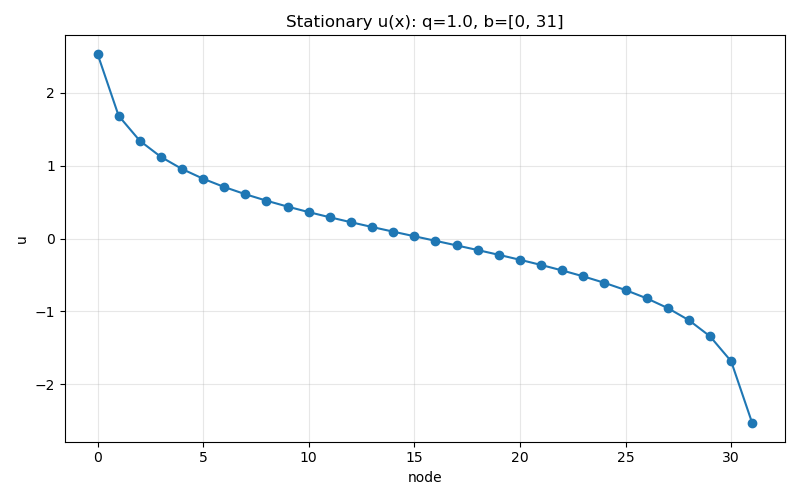} 
		\caption{Temperature profile for a homogeneous medium with nonlocality (fractional Laplace operator $-\left( -\Delta\right) ^{0{,}5}$). We note that it is evident from the plot that the hierarchy of scales does not manifest itself here.} \label{fig:lapl-frac0_5} 
	\end{minipage} \hfill 
	\begin{minipage}{0.48\textwidth} 
		\centering \includegraphics[width=\textwidth]{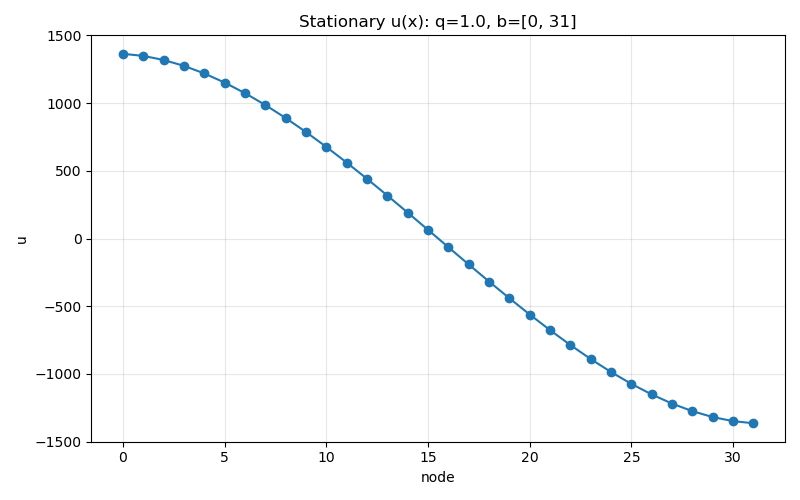} 
		\caption{Temperature profile for a homogeneous medium (power of Laplace operator $-\Delta^2$). We note that it is evident from the plot that the hierarchy of scales does not manifest itself here.} \label{fig:lapl-frac2} 
	\end{minipage} 
\end{figure}

\begin{figure}[htbp] \centering 
	\begin{minipage}{0.48\textwidth} 
		\centering \includegraphics[width=\textwidth]{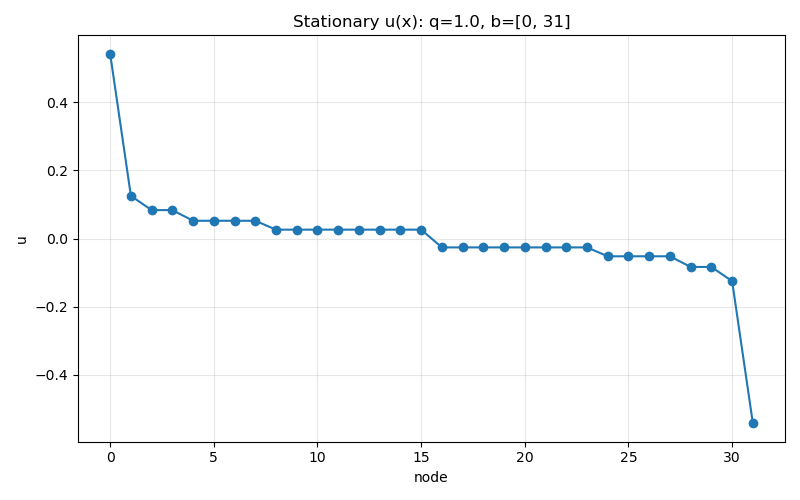} 
		\caption{Temperature profile for a hierarchical medium with nonlocality (the Vladimirov operator $V^1$)} \label{fig:vlad-alpha1} 
	\end{minipage} \hfill 
	\begin{minipage}{0.48\textwidth} 
		\centering \includegraphics[width=\textwidth]{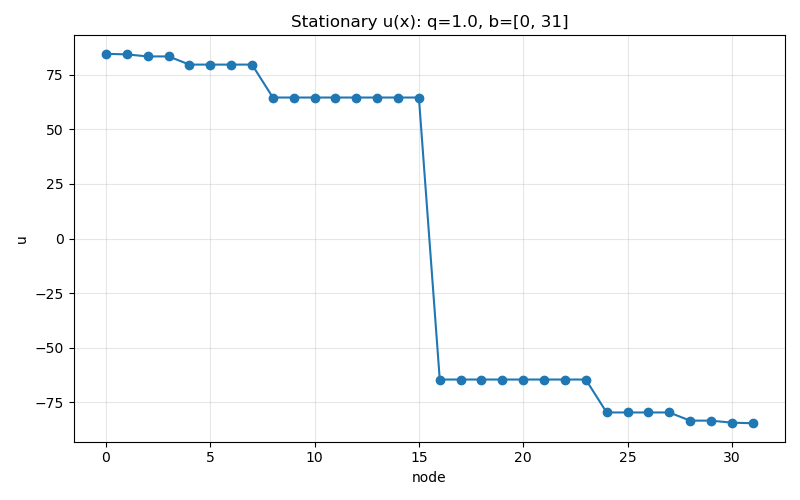} 
		\caption{Temperature profile for a hierarchical medium with nonlocality (the Vladimirov operator $V^4$)} \label{fig:vlad-alpha4} 
	\end{minipage} 
\end{figure}

We can also modify the heat conduction operator by changing the parameter $\alpha$ of the Vladimirov operator and of the operators constructed on its basis, as well as by considering the powers of the Laplace operator $-(-\Delta)^{\alpha/2}$ (we define the fractional powers of the Laplace operator through the eigenvalues and eigenfunctions). In all cases, at $\alpha>2$ (Figs. \ref{fig:lapl-a1}, \ref{fig:lapl-frac0_5}, \ref{fig:vlad-alpha1}) we suppress the large-scale inhomogeneities, and at $\alpha<2$ (Figs. \ref{fig:lapl-a4}, \ref{fig:lapl-frac2}, \ref{fig:vlad-alpha4}) --- the small-scale ones.

Note that the powers of the Laplace operator (Figs. \ref{fig:lapl-frac0_5} and \ref{fig:lapl-frac2}) should be excluded from consideration, since they do not take into account the hierarchical structure of the medium at all.

However, with all the variety of the presented generalized heat conduction operators, the choice between them, due to the lack of observational data, turns out to be similar to fitting a curve to three points, as in a well-known joke among physics students.

\section{Simulation of heat conduction at the lower levels of the hierarchy}

For the two lowest levels of the hierarchy (the level of sand grains and the level of pebbles), the authors have carried out a simulation of the heat transfer process on the basis of two-dimensional numerical models.
In \cite{DuDoBorok2026}, the cometary nucleus is not treated as a homogeneous medium; instead, its internal structure is represented as a hierarchical regolith --- a agglomerate of chaotically packed pebbles. The bulk chemical composition of the pebble matter is assumed to be similar to the mean composition of Solar System comets with the dominance of volatile components: the volume fractions are $\nu_{\rm CO_2}=0.27$, $\nu_{\rm CO}=0.05$, $\nu_{\rm H_2O}=0.11$, and that of the mineral fraction is $\nu_{\rm mineral}=0.07$, with the internal porosity of the pebble itself $\phi_{\rm pebble}=0.5$.

To calculate the thermal conductivity of an individual pebble ($k_m$), we constructed a two-dimensional numerical model with hexagonal symmetry that takes into account the contact thermal conductivity between the ice and mineral grains. The result of the simulation is the value $k_m = {0.25}~\mathrm{W\,m^{-1}\,K^{-1}}$.

The effective macroscopic thermal conductivity of the pristine nucleus ($\kappa_{\rm bulk}$) depends on the macroporosity $\phi$ and on the coordination number of the contacts $Z$. Using recent results on the decoupling of the influences of the porosity and of the coordination number on heat transfer in granular aggregates \cite{AgrGrottBlum2026}, we apply the scaling relation:
\begin{equation}
	\kappa_{\rm bulk} = 2 k_m \frac{r_{\rm contact}}{r_{\rm pebble}} F(Z,\phi),
\end{equation}
where $F(Z,\phi)$ is the dimensionless coefficient of the effective thermal conductivity. For the macroporosity $\phi=0.6$, the value $F(Z,\phi) = 0.23 \pm 0.02$ follows from \cite{AgrGrottBlum2026}. As a result, the effective thermal conductivity of the underlying cometary matter amounts to $\kappa_{\rm bulk} \approx {0.024}~\mathrm{W\,m^{-1}\,K^{-1}}$.

\section{Conclusion}
For the hierarchical structure of a cometary nucleus, we constructed a model involving two distances: metric and ultrametric (2-adic). This made it possible to use methods and concepts of $p$-adic mathematical physics.
Qualitatively different cases of generalized heat conduction operators on a lattice for a one-dimensional hierarchical medium are considered, and the corresponding temperature profiles of steady‑state regimes obtained numerically are presented.
The authors plan to use in further works a mixed heat conduction model based on a combination of Laplace and Vladimirov operators, which leads to the emergence of a hierarchy of spatial and temporal scales in the problem, which is of interest from the point of view of modeling nonstationary processes in such strongly inhomogeneous objects as cometary nuclei.

\section*{Acknowledgements}
The authors express their gratitude to the astronomer-geochemist Vera A.~Dorofeeva, Doctor of Chemical Sciences, for fruitful consultations on the questions of the evolution and origin of comets, asteroids and small bodies of the Solar System.

\section*{AI disclosure}
While working on the article, AI was used as a tool for semantic search, code development and to produce a preliminary draft of English translation. The original Russian text was written and typeset entirely by the authors. The English translation was fully reviewed, edited, and verified by the authors. All formulas in both versions were written and typeset by the authors without AI assistance.

\end{document}